\documentclass[12pt]{article}

\usepackage[utf8]{inputenc}        
\usepackage{amsmath, amssymb}      
\usepackage{graphicx}              
\usepackage{tikz}                 
\usetikzlibrary{arrows.meta,calc,decorations.pathreplacing}
\usepackage{xcolor}                
\usepackage{enumitem}              
\usepackage{natbib}                
\usepackage[hyperfootnotes=false]{hyperref} 
\usepackage{geometry}              
\usepackage{setspace}              
\usepackage{indentfirst}           
\usepackage{verbatim}              
\usepackage{booktabs}
\usepackage{threeparttable}
\usepackage{url}
\usepackage{comment}
\usepackage{placeins}
\hypersetup{
    hidelinks,
    pdfstartview=FitH,
    bookmarksopen=true
}

\usepackage{amsthm}
\newtheorem{theorem}{Theorem}

\newtheorem{condition}{Condition}

\newtheorem{definition}{Definition}

\newtheorem{lemma}{Lemma}

\renewenvironment{proof}[1][Proof]{\textbf{#1.} }{\hfill$\square$\par}
\graphicspath{{Figures/}}

\begin{document}
\title{A Certainty-Equivalent Maximin Principle for Social Evaluation under Uncertainty\thanks{
I am grateful to Simon Grant for insightful discussions that inspired this paper.
I owe a special debt to Herv\'e Moulin for his continuous guidance and encouragement throughout this research.
I also thank Anna Bogomolnaia, Marc Fleurbaey, Justin Leroux, St\'ephane Zuber, and Kaname Miyagishima for helpful comments and suggestions.
}}

\author{Sinan Ertemel\thanks{Department of Economics, Istanbul Technical University, Maçka 34367 Istanbul, Türkiye. Email: ertemels@itu.edu.tr}}

\date{January 1, 2027}

\maketitle

\begin{abstract}
\noindent
We study social evaluation when individual consumption is state contingent and outcomes are uncertain. For each individual, we evaluate an uncertain allocation by asking what constant consumption level in both states would make her indifferent to that allocation. This common level is her \emph{certainty-equivalent welfare}. We then study a maximin principle that gives priority to the individual with the lowest certainty-equivalent welfare. On a regular nonparametric two-state preference domain that contains familiar expected-utility preferences but does not impose expected utility, we show that Unanimous Indifference, Responsiveness, and a new equity axiom---\emph{Aversion to Attendant Gains}---imply this principle: whenever one allocation has a strictly higher minimum certainty-equivalent welfare level than another, it must be strictly socially preferred. The certainty-equivalent leximin ordering provides a natural complete extension, resolving tied minima by comparing the second-lowest welfare levels, then the third-lowest, and so on.
\end{abstract}

\medskip


\medskip


\onehalfspacing

\section{Introduction}

Evaluating social situations in the presence of risk and uncertainty is a central task in welfare economics and public policy analysis. When individuals face uncertain future outcomes, society must assess not only the efficiency of alternative allocations but also their fairness, particularly with respect to how risks are distributed across individuals. Since \citet{harsanyi1955cardinal}, a dominant strand of the literature has approached this problem through utilitarian aggregation under expected utility. Under the joint imposition of the Pareto principle and social rationality, this approach leads to social welfare criteria that are affine in individual utilities. While utilitarianism provides a powerful and internally consistent benchmark, it has long been criticized for its limited sensitivity to distributive concerns and for its reliance on interpersonally comparable utility measures.\footnote{Classic critiques include \citet{diamond1967cardinal}, \citet{rawls2020theory}, and \citet{sen1979personal}.}

A large body of work has sought to reconcile efficiency with equity in risky environments by relaxing some of the foundational requirements of the utilitarian framework. One line of research weakens social rationality in order to accommodate inequality aversion while preserving Pareto efficiency, as in the ex ante approaches of \citet{diamond1967cardinal} and \citet{epstein1992quadratic}. Another line maintains social rationality but relaxes the Pareto principle, allowing for non-Paretian yet inequality-averse social welfare criteria, as in \citet{adler2006inequality}. A third approach, developed by \citet{fleurbaey2010assessing}, proposes a compromise by enforcing Pareto principles in riskless situations and in risky environments without ex post inequality, leading to the Expected Equally Distributed Equivalent criterion.

In this paper, we take a different route. Our objective is to develop a social ordering for risky economic environments that respects individual preferences, incorporates strong egalitarian concerns, and remains applicable in second-best settings. To this end, we adopt the perspective of \emph{Fair Social Choice Theory} (FSCT), as developed by \citet{fleurbaey2011theory}. FSCT departs from both utilitarian welfarism and traditional Arrovian social choice by relaxing Arrow’s independence requirement while retaining efficiency and embedding explicit fairness principles drawn from the fair allocation literature. Rather than merely identifying optimal allocations, FSCT constructs \emph{fine-grained social orderings} that rank all conceivable allocations, a feature that is crucial for policy analysis in environments with incentive constraints, informational frictions, or institutional restrictions.

A defining feature of FSCT is its informational basis. Social orderings are constructed from ordinal and interpersonally noncomparable individual preferences, thereby avoiding the need for exogenously given, cardinally comparable utility measures. Interpersonal comparisons are instead grounded in preferences over resources, reflecting the view that social justice concerns the distribution of resources rather than subjective mental states. This perspective is consistent with the philosophical foundations emphasized by \citet{rawls2020theory} and \citet{sen2018collective}, while remaining firmly rooted in economic modeling.

Within this framework, egalitarian principles play a central role. FSCT highlights two prominent egalitarian orderings: the Egalitarian Walrasian ordering\footnote{
The Egalitarian Walrasian rule selects competitive equilibrium allocations that arise
when the social endowment is first divided equally across individuals. Equality is thus
imposed at the level of initial resources, while efficiency is achieved through market
competition, yielding an allocation that reconciles equal opportunity with Pareto
efficiency; see \citet{fleurbaey2008utilitarianism}.
} and the Egalitarian-Equivalent ordering of \citet{pazner1978egalitarian}. The latter evaluates individual well-being by identifying a reference bundle that renders an individual indifferent to her actual allocation and aggregates these welfare levels using the leximin criterion. In this paper, we build on the egalitarian-equivalent approach and extend it to environments with state-contingent endowments and uncertainty.

Our welfare construction has a simple resource-based interpretation. Consider an individual who receives different consumption levels depending on which state occurs. We ask what constant level of consumption in both states would make her indifferent to this uncertain bundle. This constant is her certainty-equivalent welfare level. It is expressed in units of the underlying resource and is derived from the individual's ordinal preference, without requiring interpersonal comparisons of utility.

We then apply a maximin principle to these welfare levels. Society gives priority to the individual with the lowest certainty-equivalent welfare: if the worst-off individual has a higher certainty-equivalent welfare level under one allocation than under another, the former must be socially preferred. This principle does not by itself rank allocations whose minimum welfare levels coincide. The certainty-equivalent leximin ordering provides a natural completion by comparing the second-lowest welfare levels when the minima tie, then the third-lowest, and so on until a difference is found. Thus, maximin is the principle established by our axioms, while leximin is a complete extension of that principle.

Closely related contributions are provided by \citet{miyagishima2019fair} and \citet{miyagishima2022efficiency}, who study fair social evaluation under uncertainty, assuming ordinally measurable and interpersonally noncomparable expected utility preferences. In these papers, equity is formulated primarily as an ex post requirement, expressed through statewise or dominance-based transfer principles that reduce inequality uniformly across states. Maximin social criteria based on certainty equivalents are derived by combining such equity axioms with weakened efficiency requirements and, in some cases, social rationality conditions such as Statewise Dominance.

Our approach departs from this literature in several fundamental respects. First, we do not impose statewise dominance or uniform ex post inequality reduction. Instead, we introduce an equity principle—Aversion to Attendant Gains—that targets inequalities in exposure to risk, capturing situations in which individuals are affected by the same uncertain event in opposite directions. Second, rather than relying on dominance-based rationality axioms, we adopt a robustness requirement based on responsiveness to systematic changes in individual preference representations. Third, our analysis is conducted on a regular nonparametric two-state preference domain. The domain contains familiar expected-utility preferences as special cases, but neither expected utility nor a parametric representation of attitudes toward risk is imposed. This modeling choice follows the standard methodology of Fair Social Choice Theory as developed by \citet{fleurbaey2011theory}, where working with rich preference domains is essential for obtaining sharp and substantively meaningful axiomatic characterizations. As emphasized in that framework, restricting attention to narrow parametric domains can substantially weaken the discriminatory power of fairness and robustness axioms, particularly those formulated through contour-set comparisons and changes across preference profiles.

We focus on two states, the minimal environment in which Aversion to Attendant Gains has substantive content. The axiom compares two individuals whose consumptions coincide in one state while their consumptions in the other state move toward the diagonal certainty ray $\{(c,c):c>0\}$. Richer state spaces raise additional issues: fixing the remaining state coordinates need not preserve the contour geometry used in the proof, and equity comparisons across different state pairs may require consistency conditions.\footnote{Geometrically, the map $(x,y)\mapsto(y-x,y)$ sends the certainty ray to the reference axis used by \citet{maniquet2004fair}, making the relation between the two contour constructions transparent.}

Our contribution has two main components. First, we formulate a resource-based, ordinal framework for social evaluation under uncertainty on a regular nonparametric two-state domain. The domain contains standard expected-utility preferences but allows more general attitudes toward risk, so the analysis does not depend on a particular cardinal representation.

Second, we show that Unanimous Indifference, Responsiveness, and Aversion to Attendant Gains imply the certainty-equivalent maximin principle: whenever one allocation has a strictly higher minimum certainty-equivalent welfare level than another, it must be strictly socially preferred. The distinction between maximin and leximin is important. The axioms determine comparisons whenever the minimum welfare levels differ, and the certainty-equivalent leximin ordering provides a natural complete extension when the minima coincide.

The equity axiom at the heart of this result, \emph{Aversion to Attendant Gains}, plays a central role in translating the certainty-equivalent approach into a sharply egalitarian social ordering. It captures a form of inequality aversion that is particularly salient under uncertainty, reflecting the ethical intuition that social welfare should improve when disparities in exposure to risk are reduced, especially when individuals are affected by the same event in opposite directions. Importantly, this principle is weaker than standard Pigou--Dalton transfer requirements and remains fully compatible with efficiency. Nevertheless, when combined with Unanimous Indifference and Responsiveness, it is sufficiently powerful to imply priority to the worst-off whenever the minimum certainty-equivalent welfare levels differ.

The remainder of the paper is organized as follows. Section~2 presents the formal framework, including the model, the preference domain, and the axioms used in the analysis. Section~3 states and proves the main result. Section~4 concludes by discussing the implications of the findings and outlining directions for future research.

\section{Model}

Let $N$ be a finite set of individuals with $|N|\geq2$, and let
$S=\{1,2\}$ be the set of states of nature. For the main result
we work with strictly positive state-contingent consumption. Thus, for
each individual $i\in N$, $X_i=\mathbb R_{++}^{2}$ and
$\mathcal X=\prod_{i\in N}X_i=(\mathbb R_{++}^{2})^N$. We write
$z_i=(x_i,y_i)\in X_i$, where $x_i$ and $y_i$ are individual
$i$'s consumptions in states $1$ and $2$, respectively.

Let $\mathcal R$ denote the preference domain described below. Each individual
$i\in N$ has an ex-ante preference relation
$R_i\in\mathcal R$ over $X_i$. Preferences are complete
and transitive, continuous, convex, and strictly increasing in both
state-contingent goods. The indifference and strict preference relations
associated with $R_i$ are denoted by $I_i$ and $P_i$, respectively. For
$z_i\in X_i$, let $B(R_i,z_i)=\{z_i'\in X_i:z_i'R_i z_i\}$ denote the
upper contour set of $R_i$ at $z_i$.

By completeness, continuity, and strict monotonicity, for every
$z_i\in X_i$ there exists a unique scalar $c>0$ such that
$z_iI_i c\mathbf1$.\footnote{Here $\mathbf1=(1,1)$ denotes the certainty bundle with equal consumption in the two states.}
We denote this scalar by $c(R_i,z_i)$ and call it the
\emph{certainty-equivalent welfare level} of $z_i$.

We impose two conditions on the preference domain.

\begin{condition}[Horizontal Solvability]
For every $R_i\in\mathcal R$ and every $c,b>0$, there exists a unique
$x>0$ such that $(x,b)I_i c\mathbf1$. Denote this value by $h_i(c,b)$.
The map $h_i$ is jointly continuous and strictly increasing in its first
argument.
\end{condition}

In particular, $c<b$ implies $h_i(c,b)<b$, whereas $c>b$ implies
$h_i(c,b)>b$.\footnote{Horizontal Solvability is not automatic. A
continuous, strictly increasing, convex preference can have a unique
diagonal certainty equivalent for every bundle while some indifference
curves fail to intersect an arbitrarily chosen positive horizontal line.}

\begin{condition}[Local Contour-Richness]
Whenever a finite collection of nested convex upper contour sets and
pairwise disjoint, strictly decreasing compact contour segments is
mutually consistent with strict monotonicity and convexity, the domain
contains a preference realizing the prescribed sets and segments. The
construction may also be required to leave finitely many specified upper
contour sets unchanged. The resulting preference remains continuous,
convex, and strictly increasing and satisfies Horizontal Solvability.
\end{condition}

Both conditions restrict the preference domain rather than the social
ordering.\footnote{Horizontal Solvability is satisfied by familiar
expected-utility preferences. For example, for every $p\in(0,1)$,
$U_p(x,y)=p\log x+(1-p)\log y$ represents expected utility with state
probabilities $(p,1-p)$ and logarithmic Bernoulli utility. It has
certainty-equivalent welfare level $c=x^p y^{1-p}$ and
$h_p(c,b)=c^{1/p}b^{-(1-p)/p}>0$. Thus expected utility is contained in,
but not imposed on, the domain. Local Contour-Richness is an additional
closure requirement on the larger preference domain; the modified
preferences need not themselves satisfy expected utility.}

Let $R=(R_i)_{i\in N}\in\mathcal R^N$ be a preference profile and let
$\Omega\in\mathbb R_{++}^{2}$ denote the social endowment of the two
state-contingent goods. An economy is a quadruple $E=(N,S,\Omega,R)$;
let $\mathcal E$ denote the set of all such economies. An allocation is a vector
$z=(z_i)_{i\in N}\in\mathcal X$.\footnote{For $A\subseteq N$, $z_{-A}$ and $R_{-A}$ denote the restrictions of an allocation and a preference profile to $N\setminus A$. We write $z_{-i}$ and $z_{-ij}$ for $A=\{i\}$ and $A=\{i,j\}$, respectively, and use the analogous notation for preference profiles.} It is feasible if
$\sum_{i\in N}z_i\leq\Omega$, and the set of feasible allocations is
denoted by $Z(E)$. As in
the social-ordering-function approach, feasibility restricts the
eventual choice problem but not the pairwise social ranking.

A social ordering for $E$ is a complete and transitive binary
relation on $\mathcal X$. A social ordering function $\mathbf R$
associates every economy $E\in\mathcal E$ with such an ordering
$\mathbf R(E)$. We write $z\mathbf R(E)z'$ when $z$ is socially at
least as good as $z'$, and denote the associated strict and indifferent
parts by $\mathbf P(E)$ and $\mathbf I(E)$.

The central objective is to provide an axiomatic foundation for
the certainty-equivalent maximin property. A natural complete extension
of that property applies the leximin criterion to the vector
$\bigl(c(R_i,z_i)\bigr)_{i\in N}$.

Our result relies on three axioms. First, \emph{Unanimous Indifference} requires that two allocations be deemed socially equivalent whenever all individuals are indifferent between them. This condition is weaker than the Pareto principle and is naturally satisfied by certainty-equivalent leximin orderings. Second, \emph{Responsiveness} is a robustness condition ensuring that social rankings are preserved when, for all individuals, the set of bundles weakly preferred to a given allocation shrinks for the socially preferred allocation and expands for the socially inferior one. This axiom captures the idea that social preferences should be stable under systematic local changes in individual preference representations.

Finally, \emph{Aversion to Attendant Gains} is an equity condition tailored to environments with uncertainty. Its normative motivation is that when a common uncertain event affects individuals in opposite directions, it is socially undesirable for some individuals to benefit precisely because others are harmed. This concern is especially relevant in the presence of catastrophic or systemic risks—such as natural disasters or macroeconomic shocks—where fairness calls for reducing disparities in exposure to adverse outcomes rather than rewarding gains that arise from the same event.

We now state the axioms.

Our first axiom captures a minimal efficiency requirement. Rather than imposing the
full Pareto principle at the outset, we begin with a weaker unanimity condition.

\begin{definition}
\emph{Unanimous Indifference (UI):}\textbf{\ }
Let $E=(N,S,\Omega,R)\in\mathcal{E}$ and let $z_N,z_N'\in\mathcal X$.  
If $z_i I_i z_i'$ for all $i\in N$, then $z_N \mathbf{I}(E) z_N'$.
\end{definition}

Unanimous Indifference requires that allocations leaving every individual indifferent
be regarded as socially equivalent. This condition is substantially weaker than Pareto
efficiency and is naturally satisfied by the certainty-equivalent leximin ordering.
Its role is to ensure that social evaluation does not introduce spurious distinctions
where none exist at the individual level.

In what follows, we show that although Unanimous Indifference is a deliberately weak
efficiency requirement, it becomes substantially more powerful once it is combined
with our robustness and equity axioms. In particular, Responsiveness and Aversion to
Attendant Gains amplify Unanimous Indifference into full agreement with unanimous
individual preferences. Specifically, the social ordering must respect both unanimous
weak preference and unanimous strict preference. These two
strengthened efficiency properties are defined formally below.

\begin{definition}
\emph{Unanimous Preference (UP):}\textbf{\ }
Let $E=(N,S,\Omega,R)\in\mathcal{E}$ and let $z_N,z_N'\in\mathcal X$.  
If $z_i R_i z_i'$ for all $i\in N$, then $z_N \mathbf{R}(E) z_N'$.
\end{definition}

\begin{definition}
\emph{Unanimous Strict Preference (USP):}\textbf{\ }
Let $E=(N,S,\Omega,R)\in\mathcal{E}$ and let $z_N,z_N'\in\mathcal X$.  
If $z_i P_i z_i'$ for all $i\in N$, then $z_N \mathbf{P}(E) z_N'$.
\end{definition}

The second axiom introduces a robustness requirement on social rankings. It is closely
related to the \emph{Responsiveness} condition originally proposed by \citet{maniquet2004fair}. Intuitively, Responsiveness demands that once a social ranking
between two allocations is established, it should be preserved under preference changes
that unambiguously favor the socially preferred allocation and disfavor the inferior one. Specifically, if an allocation $z_N$ is socially preferred to $z_N'$, then this ranking must remain unchanged when, for every individual, the upper contour set at $z_N$
shrinks while the upper contour set at $z_N'$ expands. This axiom can be interpreted as
a form of independence or monotonicity across preference profiles, ensuring that social
comparisons are stable with respect to clear improvements and deteriorations in
individual evaluations.

\begin{definition}
\emph{Responsiveness (R):}\textbf{\ }Let $E=(N,S,\Omega ,R)\in \mathcal{E}$
and $E^{\prime }=(N,S,\Omega ,R^{\prime })\in \mathcal{E}$ be given. Let $z_{N},z_{N}^{\prime }\in\mathcal X$. If $B(R_{i}^{\prime },z_{i})\subseteq
B(R_{i},z_{i})$ and $B(R_{i}^{\prime },z_{i}^{\prime })\supseteq
B(R_{i},z_{i}^{\prime })$ for all $i\in N$, then $\{z_{N}\mathbf{R}(E)z_{N}^{\prime }\}\Rightarrow \{z_{N}\mathbf{R}(E^{\prime })z_{N}^{\prime
}\}$ and $\{z_{N}\mathbf{P}(E)z_{N}^{\prime }\}\Rightarrow \{z_{N}\mathbf{P}(E^{\prime })z_{N}^{\prime }\}$.
\end{definition}

While we adopt Unanimous Indifference and Responsiveness from the existing fair social
choice literature, our contribution departs from \citet{maniquet2004fair} in both the
nature of the equity requirement and the economic environment to which it is applied.
That work studies fairness in production and cost-sharing problems with a private
and a nonrival good, whereas we focus on uncertainty and heterogeneous risk exposure
across individuals. Our third axiom, \emph{Aversion to Attendant Gains}, is specifically
tailored to capture egalitarian concerns arising from asymmetric exposure to uncertain
events, rather than from differential contributions to production.

As we show below, the interaction of Unanimous Indifference, Responsiveness, and
Aversion to Attendant Gains leads to a strong egalitarian conclusion: social evaluation
must satisfy the certainty-equivalent maximin property. In this respect, our result follows the general
methodological logic of the fair social choice approach while addressing the distinct problem of evaluating state-contingent allocations under uncertainty.

Finally, we introduce an equity criterion tailored to our framework, inspired by the
\emph{Free Lunch Aversion} axiom.\footnote{The Free Lunch Aversion axiom is introduced
by \citet{maniquet2004fair} and is itself inspired by the \emph{No Private Transfers}
axiom of \citet{moulin1987egalitarian}.} Aversion to Attendant Gains is a minimal
inequality-aversion requirement whose ethical motivation was discussed in the
Introduction. It is designed to capture fairness concerns that arise specifically in
environments with uncertainty, where individuals may be exposed to the same unforeseen
event in opposite directions.

\begin{definition}
\emph{Aversion to Attendant Gains (AAG) with respect to state \( s \):}
Let $E=(N,S,\Omega ,R)\in \mathcal{E}$ be given. Let $z_{N},z_{N}^{\prime }\in\mathcal X$ be two allocations such that there exist distinct individuals $i,j\in N$, states $s,t\in S$ with $t\neq s$, and $\Delta>0$ satisfying
\[
z_{is}'=z_{js}'=z_{is}=z_{js},\qquad
z_{it}'=z_{it}+\Delta,\qquad
z_{jt}'=z_{jt}-\Delta,
\]
\[
z_{it}<z_{it}'<z_{is}=z_{js}<z_{jt}'<z_{jt},
\]
and $z_{kr}'=z_{kr}$ for every $(k,r)\notin\{(i,t),(j,t)\}$.
Then $z_{N}^{\prime }\mathbf{P}(E)z_{N}$.
\end{definition}

The axiom formalizes the idea that when two individuals face differential exposure to a
common risk, it is socially desirable to reduce this disparity through transfers that
mitigate the unequal impact of the event. In particular, if one individual benefits
from an unexpected event while another is harmed by the same event, a transfer that
reduces the gap in their exposure to risk should be regarded as a social improvement,
provided that the individuals’ relative positions with respect to the certainty ray
remain unchanged. In this sense, Aversion to Attendant Gains targets inequality in
\emph{risk exposure} rather than inequality in realized outcomes. Aversion to Attendant Gains is strictly weaker than the Pigou--Dalton transfer principle
and, unlike Pigou--Dalton transfers, it does not conflict with efficiency.\footnote{See
Theorem~2.1 in \citet{fleurbaey2011theory}.} This makes it particularly well suited for
uncertain environments, where stronger transfer principles may be incompatible with
basic efficiency requirements.

\begin{figure}[!htbp]
    \centering
    \resizebox{0.72\textwidth}{!}{%
\begin{tikzpicture}[
  x=1cm,y=1cm,>=Latex,
  line cap=round,
  line join=round,
  axis/.style={->,line width=0.7pt},
  contour/.style={line width=0.85pt},
  postcontour/.style={dashed,line width=0.85pt},
  guide/.style={densely dashed,line width=0.5pt},
  transfer/.style={-Latex,line width=0.65pt},
  point/.style={circle,fill=black,inner sep=1.15pt},
  lab/.style={font=\small},
  plabel/.style={font=\footnotesize}
]


\draw[axis] (0,0) -- (9.10,0)
  node[below] {state 1};

\draw[axis] (0,0) -- (0,7.15)
  node[left] {state 2};

\draw[line width=0.75pt]
  (0,0) -- (6.75,6.75);

\node[plabel,anchor=west]
  at (6.76,6.87)
  {certainty ray};


\def\ybar{4.00}

\draw[guide]
  (0,\ybar) -- (8.35,\ybar);

\node[lab,left]
  at (0,\ybar)
  {$\bar y$};

%

\coordinate (barzi) at (1.60,\ybar);
\coordinate (zip)   at (2.40,\ybar);

\coordinate (zjp)   at (5.60,\ybar);
\coordinate (barzj) at (6.40,\ybar);


\coordinate (zi) at (1.00,6.40);

\coordinate (zj) at (8.00,3.20);


\coordinate (ci)
  at (2.52982,2.52982);

\coordinate (cip)
  at (3.09839,3.09839);

\coordinate (cjp)
  at (4.73286,4.73286);

\coordinate (cj)
  at (5.05964,5.05964);

%

\draw[
  contour,
  samples=200,
  smooth,
  domain=0.92:5.25
]
  plot (\x,{6.40/\x});

\draw[
  postcontour,
  samples=200,
  smooth,
  domain=1.38:6.25
]
  plot (\x,{9.60/\x});

%

\draw[
  postcontour,
  samples=200,
  smooth,
  domain=3.20:8.80
]
  plot (\x,{22.40/\x});

\draw[
  contour,
  samples=200,
  smooth,
  domain=3.66:8.90
]
  plot (\x,{25.60/\x});


\draw[transfer]
  ($(barzi)+(0,0.26)$)
  --
  node[plabel,above=2pt] {$\Delta$}
  ($(zip)+(0,0.26)$);

\draw[transfer]
  ($(barzj)+(0,0.26)$)
  --
  node[plabel,above=2pt] {$\Delta$}
  ($(zjp)+(0,0.26)$);


\foreach \P in
  {zi,barzi,zip,ci,cip,cjp,cj,zjp,barzj,zj}
  {\node[point] at (\P) {};}


\node[plabel,anchor=south west]
  at ($(zi)+(-0.10,-0.09)$)
  {$z_i=(x_i,y_i)$};

\node[plabel,anchor=north east]
  at ($(barzi)+(0.10,-0.06)$)
  {$\bar z_i$};

\node[plabel,anchor=north west]
  at ($(zip)+(0.10,0.17)$)
  {$z_i'$};

\node[plabel,anchor=north east]
  at ($(zjp)+(0.06,0.16)$)
  {$z_j'$};

\node[plabel,anchor=north west]
  at ($(barzj)+(0.10,0.16)$)
  {$\bar z_j$};

\node[plabel,anchor=west]
  at ($(zj)+(0.06,0.13)$)
  {$z_j=(x_j,y_j)$};


\node[plabel,anchor=east]
  at ($(ci)+(-0.18,-0.01)$)
  {$(c_i,c_i)$};

\node[plabel,anchor=west]
  at ($(cip)+(0.12,0.00)$)
  {$(c_i',c_i')$};

\node[plabel,anchor=east]
  at ($(cjp)+(-0.12,0.00)$)
  {$(c_j',c_j')$};

\node[plabel,anchor=south west]
  at ($(cj)+(0.18,-0.20)$)
  {$(c_j,c_j)$};


\node[plabel]
  at (1.49,5.28)
  {$R_i$};

\node[plabel]
  at (7.48,3.19)
  {$R_j$};

\end{tikzpicture}%
    }

    \caption{The certainty-equivalent leximin ordering satisfies
    Aversion to Attendant Gains.}

    \label{fig:aag}
\end{figure}
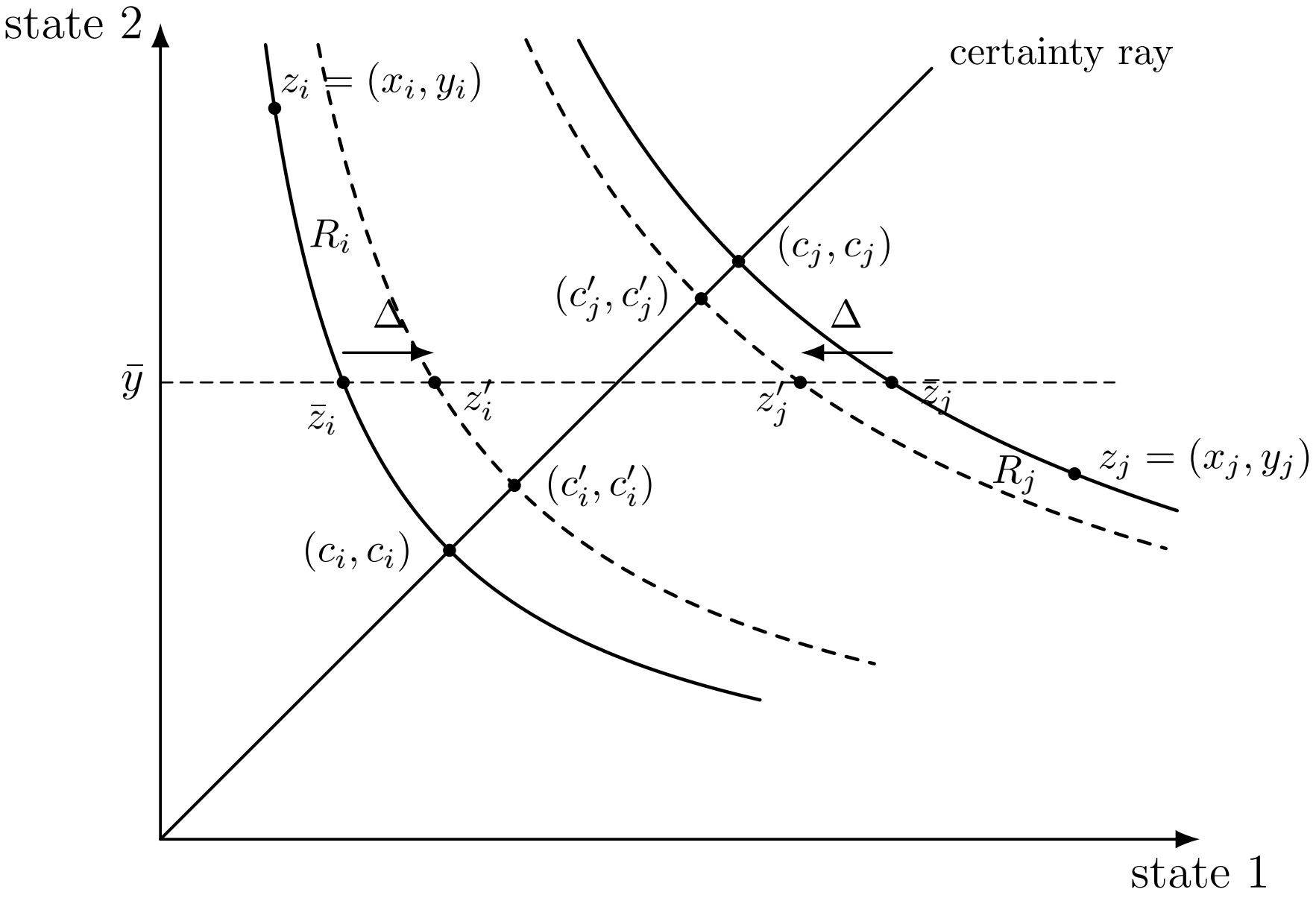

Figure~\ref{fig:aag} illustrates why the certainty-equivalent leximin ordering satisfies AAG. Holding all other bundles fixed, Unanimous Indifference allows the two relevant bundles to be replaced by indifferent representatives $\bar z_i=(\bar x_i,\bar y)$ and $\bar z_j=(\bar x_j,\bar y)$ on a common second-state level. An AAG transfer to $z_i'=(x_i',\bar y)$ and $z_j'=(x_j',\bar y)$ satisfies $\bar x_i<x_i'<\bar y<x_j'<\bar x_j$. Writing $c_i=c(R_i,\bar z_i)$, $c_i'=c(R_i,z_i')$, $c_j'=c(R_j,z_j')$, and $c_j=c(R_j,\bar z_j)$, strict monotonicity gives $c_i<c_i'<\bar y<c_j'<c_j$. Thus the first affected component of the ordered welfare vector rises, and the certainty-equivalent leximin ordering strictly prefers the post-transfer allocation.

\section{Results}

We begin by defining the certainty-equivalent maximin property.
A social ordering function is said to satisfy the \emph{certainty-equivalent maximin property on $\mathcal X$} if, for every two-state economy $E=(N,S,\Omega,R)$ and every $z_N,z_N'\in\mathcal X$,
\[
\min_{i\in N} c(R_i,z_i) > \min_{i\in N} c(R_i,z_i')
\quad \Longrightarrow \quad
z_N \mathbf{P}(E) z_N'.
\]
The property determines comparisons whenever the two minimum welfare levels differ. When the minima coincide, the theorem does not characterize how all such cases are resolved.

A prominent example of such an ordering is the \emph{leximin} ordering. Let
$\succsim_L$ denote the usual leximin order on $\mathbb{R}_+^N$.\footnote{For two
vectors $u_N,v_N\in\mathbb{R}_+^N$, we have $u_N\succsim_L v_N$ if the smallest
component of $u_N$ exceeds that of $v_N$; if they are equal, the comparison proceeds
to the second smallest component, and so on.}
The \emph{Certainty-Equivalent Welfare Leximin Ordering}, denoted $\mathbf{R}^C$,
applies the leximin criterion to vectors of individual certainty-equivalent welfare
levels. Formally, for any $R\in\mathcal{R}^N$ and any $z_N,z_N'\in\mathcal X$,
\[
z_N \mathbf{R}^C(E) z_N'
\quad \Longleftrightarrow \quad
\bigl(c(R_i,z_i)\bigr)_{i\in N} \succsim_L
\bigl(c(R_i,z_i')\bigr)_{i\in N}.
\]
We denote the strict and indifference parts of $\mathbf R^C$ by
$\mathbf P^C$ and $\mathbf I^C$, respectively.

Before stating the main result, we establish two auxiliary
lemmas. These results clarify the efficiency implications of our axioms and show
how relatively weak requirements already impose strong efficiency properties.
In particular, while \emph{Unanimous Indifference} is a minimal efficiency condition,
we show that combining it with \emph{Responsiveness} and \emph{Aversion to Attendant
Gains} implies the stronger conditions of \emph{Unanimous Preference} and
\emph{Unanimous Strict Preference}.

\begin{lemma}
If a social ordering function satisfies Unanimous Indifference and Responsiveness on $\mathcal X$,
then it satisfies Unanimous Preference on $\mathcal X$.
\end{lemma}

\begin{proof}
Suppose, toward a contradiction, that Unanimous Preference fails. Then there
are an economy $E=(N,S,\Omega,R)$ and $z^1,z^2\in\mathcal X$ such that
$z_i^2R_i z_i^1$ for every $i$, but
\(
z^1\mathbf P(E)z^2.
\)
Indeed, completeness implies this strict reverse social preference, while
Unanimous Indifference rules out the case in which all individuals are
indifferent.

First suppose that only individual $i$ strictly prefers $z_i^2$ to $z_i^1$.
By Horizontal Solvability applied to $c(R_i,z_i^1)$, choose $z_i^3$ such that
$z_i^3I_i z_i^1$ and $y_i^3>y_i^1,y_i^2$, and let $C$ be the convex hull of
\[
\{(x_i,y_i)\in B(R_i,z_i^1):y_i\ge y_i^3\}
\cup B(R_i,z_i^2).
\]
Since the relevant upper contour sets are closed, convex, and nested, a standard supporting-line argument implies that the lower boundary of $C$ meets the indifference curve through $z_i^2$. Let $z_i^4$ be such a contact point, so that $z_i^4I_i z_i^2$.

By Local Contour-Richness, choose $R_i'\in\mathcal R$ such that
\(
B(R_i',z_i^3)=C.
\)
Since $z_i^4$ lies on the lower boundary of $C$, $z_i^3I_i'z_i^4$.
Moreover,
\[
B(R_i',z_i^3)\subseteq B(R_i,z_i^3),\qquad
B(R_i',z_i^4)\supseteq B(R_i,z_i^4).
\]

Then Unanimous Indifference gives
\(
(z_i^3,z_{-i}^1)\mathbf I(E)z^1
\quad\text{and}\quad
(z_i^4,z_{-i}^2)\mathbf I(E)z^2.
\)
Thus, by transitivity, $z^1\mathbf P(E)z^2$ implies
$(z_i^3,z_{-i}^1)\mathbf P(E)(z_i^4,z_{-i}^2)$.

Let $E'=(N,S,\Omega,(R_i',R_{-i}))$. Responsiveness gives
$(z_i^3,z_{-i}^1)\mathbf P(E')(z_i^4,z_{-i}^2)$, whereas Unanimous Indifference gives
$(z_i^3,z_{-i}^1)\mathbf I(E')(z_i^4,z_{-i}^2)$, a contradiction.

If more than one individual strictly prefers $z^2$ to $z^1$, list
those individuals as $i_1,\ldots,i_k$ and let $z(t)$ be obtained from
$z^1$ by replacing the bundles of $i_1,\ldots,i_t$ by their bundles in
$z^2$. Unanimous Indifference gives $z(k)\mathbf I(E)z^2$, and hence
$z^1\mathbf P(E)z(k)$. If $z(t-1)\mathbf P(E)z(t)$ failed for every
$t$, completeness would imply $z(t)\mathbf R(E)z(t-1)$ for every $t$,
so transitivity would give $z(k)\mathbf R(E)z^1$, a contradiction.
Thus some adjacent pair has the required strict social ranking, and the
preceding one-individual argument applies.

Hence Unanimous Preference holds.
\end{proof}

\begin{figure}[!htbp]
    \centering
    \resizebox{0.72\textwidth}{!}{%
\begin{tikzpicture}[
  x=1cm,y=1cm,>=Latex,
  line cap=round,
  line join=round,
  axis/.style={->,line width=0.7pt},
  contour/.style={line width=0.85pt},
  newcontour/.style={dashed,line width=0.85pt},
  guide/.style={densely dashed,line width=0.5pt},
  point/.style={circle,fill=black,inner sep=1.15pt},
  lab/.style={font=\small},
  plabel/.style={font=\footnotesize}
]


\draw[axis] (0,0) -- (9.10,0)
  node[below] {state 1};

\draw[axis] (0,0) -- (0,7.15)
  node[left] {state 2};


\coordinate (z3) at (1.00,6.00);
\coordinate (z1) at (4.00,1.50);

\coordinate (z2) at (4.60,4.2688);
\coordinate (z4) at (6.00,3.2727);


\draw[
  contour,
  samples=180,
  smooth,
  domain=0.86:5.10
]
  plot (\x,{6.0/\x});

\draw[
  contour,
  samples=180,
  smooth,
  domain=3.85:8.30
]
  plot (\x,{19.63636/\x});


\draw[newcontour] (z3) -- (z4);


\draw[guide] (0,6.00) -- (z3);

\node[lab,left]
  at (0,6.00)
  {$y_i^3$};


\foreach \P in {z3,z1,z2,z4}
  {\node[point] at (\P) {};}


\node[plabel,anchor=south west]
  at ($(z3)+(0.14,0.05)$)
  {$z_i^3$};

\node[plabel,anchor=north east]
  at ($(z1)+(-0.08,0.14)$)
  {$z_i^1$};

\node[plabel,anchor=south west]
  at ($(z2)+(0.04,0.09)$)
  {$z_i^2$};

\node[plabel,anchor=south west]
  at ($(z4)+(0.06,0.06)$)
  {$z_i^4$};


\node[plabel]
  at (5.42,1.00)
  {$R_i$};

\node[plabel]
  at (7.65,2.82)
  {$R_i$};

\node[plabel]
  at (3.35,4.23)
  {$R_i'$};

\end{tikzpicture}%
    }

\caption{Contour deformation used in the proof of Lemma~1.
The dashed segment is the new portion of the $R_i'$-indifference curve along the lower boundary of $C$.}

    \label{fig:lemma1}
\end{figure}
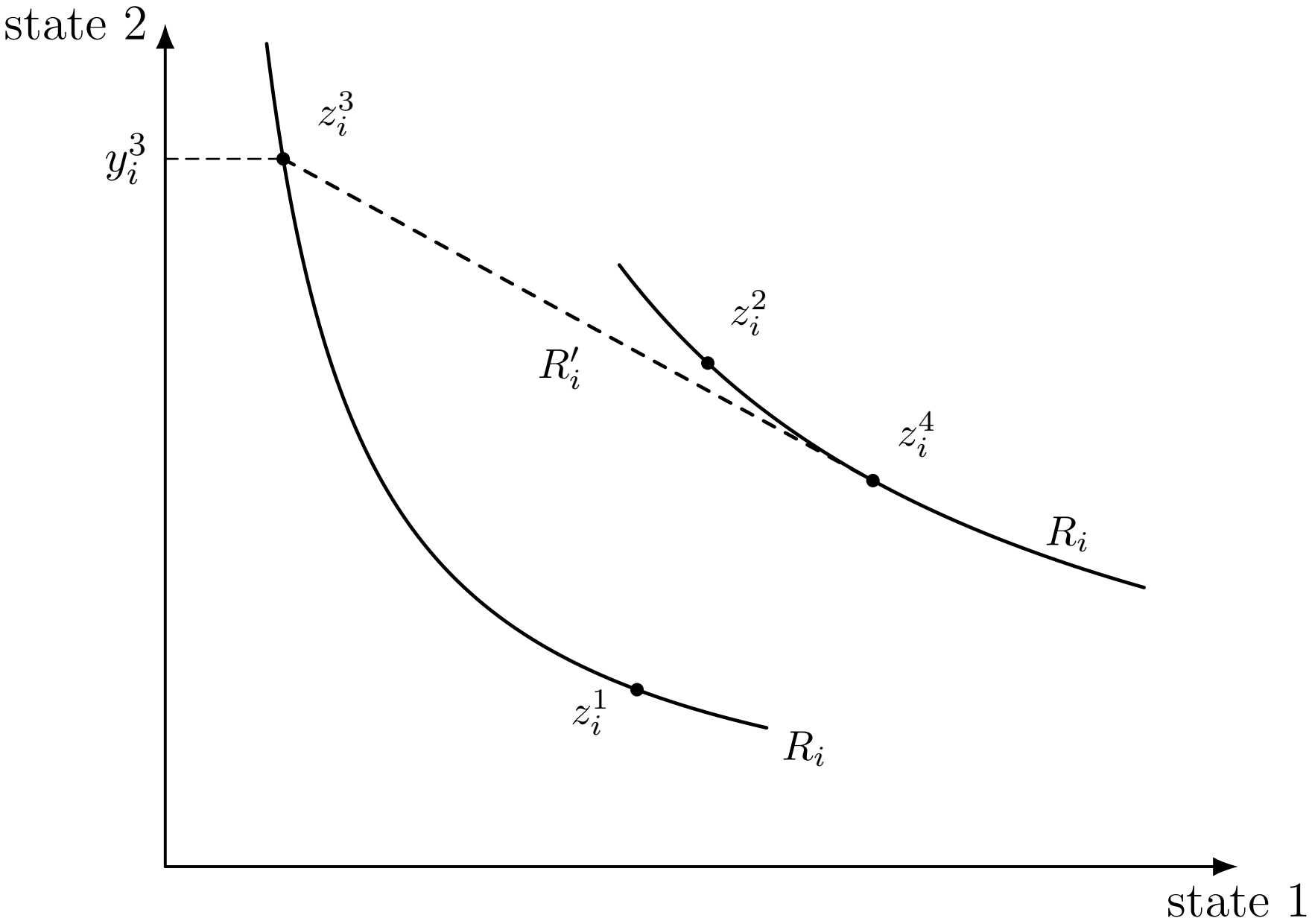

\begin{lemma}
If a social ordering function satisfies Unanimous Preference on $\mathcal X$
and Aversion to Attendant Gains, then it satisfies Unanimous Strict Preference
on $\mathcal X$.
\end{lemma}

\begin{figure}[!htbp]
    \centering
    \resizebox{0.72\textwidth}{!}{%
\begin{tikzpicture}[
  x=1cm,y=1cm,>=Latex,
  line cap=round,
  line join=round,
  axis/.style={->,line width=0.7pt},
  contour/.style={line width=0.85pt},
  guide/.style={densely dashed,line width=0.5pt},
  transfer/.style={-Latex,line width=0.65pt},
  point/.style={circle,fill=black,inner sep=1.15pt},
  lab/.style={font=\small},
  plabel/.style={font=\footnotesize}
]


\draw[axis] (0,0) -- (9.10,0)
  node[below] {state 1};

\draw[axis] (0,0) -- (0,7.15)
  node[left] {state 2};

\draw[line width=0.75pt] (0,0) -- (6.75,6.75);

\node[plabel,anchor=west]
  at (6.78,6.97)
  {certainty ray};


\def\blevel{4.00}

\draw[line width=0.55pt]
  (0,\blevel) -- (8.35,\blevel);

\node[lab,left]
  at (0,\blevel)
  {$b$};

%

\coordinate (h2) at (1.50,\blevel);
\coordinate (q2) at (2.20,\blevel);
\coordinate (cb) at (4.00,\blevel);
\coordinate (q1) at (5.70,\blevel);
\coordinate (h1) at (6.40,\blevel);


\coordinate (z2)  at (1.00,4.899);
\coordinate (tz2) at (2.00,5.00);

\coordinate (z1)  at (4.00,5.00);
\coordinate (tz1) at (5.12,5.00);


\draw[
  contour,
  samples=180,
  smooth,
  domain=0.60:5.40
]
  plot (\x,{4.898979486/sqrt(\x)});

\draw[
  contour,
  samples=180,
  smooth,
  domain=1.00:6.20
]
  plot (\x,{7.071067812/sqrt(\x)});


\draw[
  contour,
  samples=180,
  smooth,
  domain=2.85:8.80
]
  plot (\x,{20.0/\x});

\draw[
  contour,
  samples=180,
  smooth,
  domain=3.55:8.95
]
  plot (\x,{25.6/\x});


\foreach \P in {h2,q2,q1,h1,z2,tz2,z1,tz1}
  {\node[point] at (\P) {};}


\foreach \P in {h2,q2,cb,q1,h1}
  {\draw[guide] (\P) -- (\P|-0,0);}


\node[plabel,anchor=north east]
  at ($(h2|-0,0)+(0.22,-0.10)$)
  {$x_2$};

\node[plabel,anchor=north west]
  at ($(q2|-0,0)+(-0.41,-0.10)$)
  {$x_2+\Delta$};

\node[plabel,anchor=north]
  at ($(cb|-0,0)+(0,-0.10)$)
  {$b$};

\node[plabel,anchor=north east]
  at ($(q1|-0,0)+(0.69,-0.10)$)
  {$x_1-\Delta$};

\node[plabel,anchor=north west]
  at ($(h1|-0,0)+(-0.09,-0.10)$)
  {$x_1$};



\node[plabel,anchor=north east]
  at ($(h2)+(0.03,-0.15)$)
  {$\hat z_2$};

\node[plabel,anchor=north west]
  at ($(q2)+(-0.08,-0.15)$)
  {$q_2$};

\node[plabel,anchor=north east]
  at ($(q1)+(0.47,-0.15)$)
  {$q_1$};

\node[plabel,anchor=north west]
  at ($(h1)+(-.08,-0.15)$)
  {$\hat z_1$};


\node[plabel,anchor=east]
  at ($(z2)+(-0.13,-0.04)$)
  {$z_2$};

\node[plabel,anchor=south west]
  at ($(tz2)+(0.13,-0.19)$)
  {$\tilde z_2$};

\node[plabel,anchor=north east]
  at ($(z1)+(0.03,0.10)$)
  {$z_1$};

\node[plabel,anchor=south west]
  at ($(tz1)+(0.13,-0.12
  )$)
  {$\tilde z_1$};


\node[plabel]
  at (0.93,6.15)
  {$R_2$};

\node[plabel]
  at (7.30,3.22)
  {$R_1$};


\draw[transfer]
  ($(h2)+(0,0.26)$)
  --
  node[plabel,above=2pt] {$\Delta$}
  ($(q2)+(0,0.26)$);

\draw[transfer]
  ($(h1)+(0,0.26)$)
  --
  node[plabel,above=2pt] {$\Delta$}
  ($(q1)+(0,0.26)$);

\end{tikzpicture}%
    }

    \caption{Construction for the proof of Lemma~2
    in the original state coordinates.}

    \label{fig:lemma2}
\end{figure}
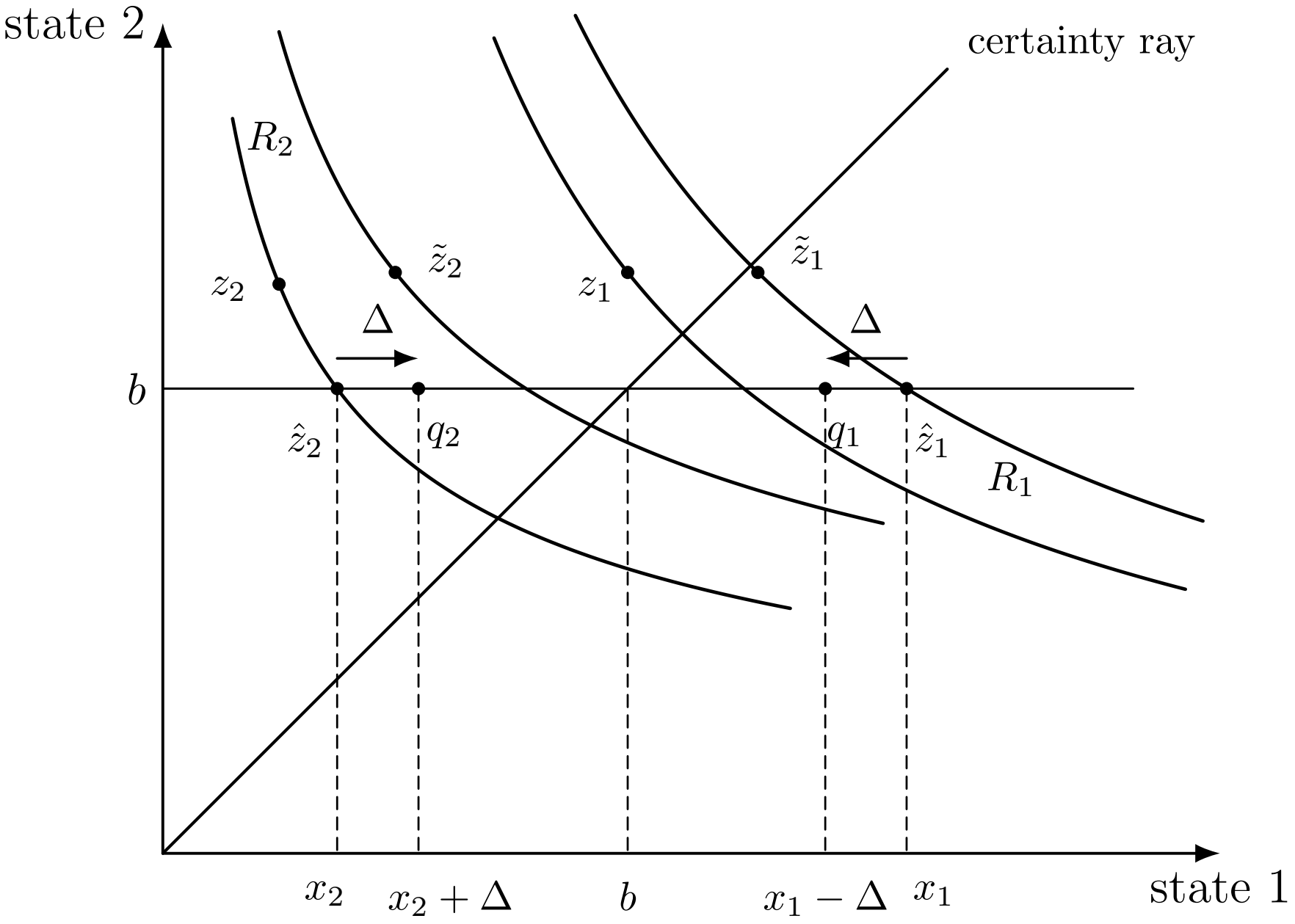

\begin{proof}
Suppose that $\mathbf R$ satisfies Unanimous Preference and Aversion to
Attendant Gains. Assume, toward a contradiction, that there are an economy
$E=(N,S,\Omega,R)$ and allocations $z,\tilde z\in\mathcal X$ such that
$\tilde z_iP_i z_i$ for every $i\in N$, while
\(
z\mathbf R(E)\tilde z.
\)

Choose individual $1$ so that \(c(R_1,z_1)\ge c(R_i,z_i)\) for every
$i\in N$, and choose any $2\ne1$. Since $\tilde z_1P_1z_1$,
\(c(R_1,\tilde z_1)>c(R_1,z_1)\ge c(R_2,z_2)\). Choose $b$ strictly
between $c(R_2,z_2)$ and $c(R_1,\tilde z_1)$. By Horizontal Solvability,
there exist $x_1,x_2>0$ such that \((x_1,b)I_1\tilde z_1\) and
\((x_2,b)I_2z_2\). Strict monotonicity implies \(x_2<b<x_1\).

Because \((x_1,b)I_1\tilde z_1P_1z_1\) and \(\tilde z_2P_2z_2I_2(x_2,b)\),
continuity allows us to choose $\Delta>0$ sufficiently small that
\(
x_2+\Delta<b<x_1-\Delta,
\)
and
\(
(x_1-\Delta,b)P_1z_1, \text{ }
\tilde z_2P_2(x_2+\Delta,b).
\)

Let
\(
\hat z=((x_1,b),(x_2,b),z_{-12})
\)
and
\(
q=((x_1-\Delta,b),(x_2+\Delta,b),z_{-12}).
\)
Figure~\ref{fig:lemma2} illustrates the construction. Aversion to
Attendant Gains, with individual $2$ as the recipient and individual $1$
as the donor, gives
\(
q\mathbf P(E)\hat z.
\)

Unanimous Preference applied in both directions gives
\(
\hat z\mathbf I(E)(\tilde z_1,z_{-1}),
\)
and Unanimous Preference also gives
\(
(\tilde z_1,z_{-1})\mathbf R(E)z.
\)
Together with $z\mathbf R(E)\tilde z$, transitivity yields
\(
q\mathbf P(E)\tilde z.
\)

On the other hand, every individual strictly prefers her bundle in
$\tilde z$ to her bundle in $q$. For individual $1$,
\(
\tilde z_1I_1(x_1,b)P_1(x_1-\Delta,b)=q_1;
\)
for individual $2$, this follows from the preceding strict comparison;
and for every $i\ne1,2$,
\(
\tilde z_iP_i z_i=q_i.
\)
Unanimous Preference therefore gives
\(
\tilde z\mathbf R(E)q,
\)
contradicting $q\mathbf P(E)\tilde z$.

Hence Unanimous Strict Preference holds.
\end{proof}

The previous two lemmas establish that the axioms jointly imply not only agreement with
individual indifference relations, but also agreement with unanimous weak and strict
preferences. We can now state the main result.

\begin{theorem}
The certainty-equivalent leximin ordering $\mathbf R^C$ satisfies
Unanimous Indifference, Responsiveness, and Aversion to Attendant Gains.
Conversely, every social ordering function satisfying these axioms
satisfies the certainty-equivalent maximin property on $\mathcal X$.
\end{theorem}

\begin{proof}
For the direct part, UI is immediate because individual indifference
implies equality of certainty-equivalent welfare levels. For
Responsiveness, $B(R_i',z_i)\subseteq B(R_i,z_i)$ and
$B(R_i',z_i')\supseteq B(R_i,z_i')$ imply
$c(R_i',z_i)\ge c(R_i,z_i)$ and
$c(R_i',z_i')\le c(R_i,z_i')$, so weak and strict leximin comparisons
are preserved. Finally, under an AAG transfer with common fixed-state
consumption $y$,
$c(R_i,z_i)<c(R_i,z_i')<y<c(R_j,z_j')<c(R_j,z_j)$,
while all other welfare levels are unchanged. Hence the first affected
component of the ordered welfare vector rises, so
$z'\mathbf P^C(E)z$. Thus $\mathbf R^C$ satisfies all three axioms.

Conversely, let $\mathbf R$ satisfy the three axioms. By Lemmas~1 and~2,
it satisfies UP and USP. Suppose
$\min_i c(R_i,z_i)<\min_i c(R_i,z_i')$ but
$z\mathbf R(E)z'$. Write $c_i=c(R_i,z_i)$,
$c_i'=c(R_i,z_i')$, $m'=\min_i c_i'$, and
$M=\{i:c_i<m'\}$. Then $M\neq\varnothing$. If $M=N$, every individual
strictly prefers $z'$ to $z$, contradicting USP. Hence assume $M\neq N$.

We show that the low-welfare set can be enlarged by one individual.
Choose $1\in M$ and $2\notin M$, let $\ell=\max_{i\in M}c_i$, and choose
$\ell<\alpha<\beta<m'$. Replace $z_2'$ and $z_1'$ by
$\alpha\mathbf1$ and $\beta\mathbf1$. By UP the assumed social ranking
is preserved. Relabeling the modified allocation and its minimum, we may
assume $c_1<m'=c_2'<c_1'<c_2$. By UI, replace the bundles of individuals
$1$ and $2$ at both allocations by their certainty equivalents. Thus,
with $a=(c_1\mathbf1,c_2\mathbf1,z_{-12})$ and
$a'=(c_1'\mathbf1,m'\mathbf1,z_{-12}')$, we have
$a\mathbf R(E)a'$.

Recall that $h_i(r,y)$ is the unique $x>0$ such that
$(x,y)I_i r\mathbf1$. Choose
$c_1<\underline y<\overline y<d^*<m'$ and set
$a_0=h_1(c_1,\underline y)$. Choose $\eta>0$ with
$a_0+\eta<\underline y$. By uniform continuity of $h_2$ on
$[d^*,c_2]\times[\underline y,\overline y]$, choose, refining if
necessary so that $K\ge2$, a partition
$c_2=d_0>d_1>\cdots>d_K=d^*$ such that
$0<h_2(d_{k-1},y)-h_2(d_k,y)<\eta$ throughout the rectangle. Choose
$\underline y=y_1<\cdots<y_K<\overline y$ and define
$v_k=h_2(d_{k-1},y_k)$, $w_k=h_2(d_k,y_k)$, and
$\Delta_k=v_k-w_k$. Then
\[
a_0<a_0+\Delta_k<y_k<w_k<v_k
\qquad(k=1,\ldots,K).
\tag{1}
\]

For $k<K$, let $\Gamma_k$ be the segment joining
$A_k=(a_0+\Delta_k,y_k)$ and $B_k=(a_0,y_{k+1})$. These segments are
pairwise disjoint, strictly decreasing, and lie strictly between the
contours through $c_1\mathbf1$ and $c_1'\mathbf1$. Local
contour-richness therefore yields a preference $\widehat R_1$ such that
\[
B(\widehat R_1,c_1\mathbf1)=B(R_1,c_1\mathbf1),\qquad
B(\widehat R_1,c_1'\mathbf1)=B(R_1,c_1'\mathbf1),
\tag{2}
\]
and $A_k\widehat I_1B_k$ for every $k<K$. Let
$\widehat E=(N,S,\Omega,(\widehat R_1,R_{-1}))$. Responsiveness gives
$a\mathbf R(\widehat E)a'$.

For $k=1,\ldots,K$, define
\[
p^k=((a_0,y_k),(v_k,y_k),z_{-12}),\qquad
q^k=((a_0+\Delta_k,y_k),(w_k,y_k),z_{-12}).
\]
By (1), AAG gives
$q^k\mathbf P(\widehat E)p^k$. Moreover, (2) and UI give
$p^1\mathbf I(\widehat E)a$ and
$q^k\mathbf I(\widehat E)p^{k+1}$ for $k<K$, since
$(w_k,y_k)$ and $(v_{k+1},y_{k+1})$ have the same
certainty-equivalent welfare level $d_k$. Hence
\[
q^K\mathbf P(\widehat E)p^K
\mathbf I(\widehat E)q^{K-1}\mathbf P(\widehat E)p^{K-1}
\mathbf I(\widehat E)\cdots
\mathbf I(\widehat E)q^1\mathbf P(\widehat E)p^1
\mathbf I(\widehat E)a\mathbf R(\widehat E)a',
\]
so $q^K\mathbf P(\widehat E)a'$.

At $q^K$, individual $2$ has certainty-equivalent welfare level
$d^*<m'$. Individual $1$ also has certainty-equivalent welfare below
$m'$, because both coordinates of
$q_1^K=(a_0+\Delta_K,y_K)$ are below $m'$. All other bundles in the
first allocation are unchanged, whereas at $a'$ every individual has
certainty-equivalent welfare at least $m'$. Hence the new low-welfare
set is exactly $M\cup\{2\}$.

Repeating this expansion at most $|N|-|M|$ times yields a comparison in
which every individual is below the minimum welfare level of the second
allocation while the first remains weakly socially preferred. This
contradicts USP. Therefore
\[
\min_i c(R_i,z_i)<\min_i c(R_i,z_i')
\quad\Longrightarrow\quad
z'\mathbf P(E)z,
\]
which is the certainty-equivalent maximin property.
\end{proof}

\section{Concluding Remarks}

This paper studies the social evaluation of allocations under risk and uncertainty from
a fairness-based perspective. Departing from utilitarian aggregation under expected
utility, we adopt the framework of Fair Social Choice Theory to construct social
orderings that respect individual preferences while incorporating explicit egalitarian
concerns. Individual well-being is evaluated through certainty-equivalent allocations.
Our axioms identify a certainty-equivalent maximin requirement, for which the
certainty-equivalent leximin ordering provides a natural complete extension.

Our main contribution is an axiomatic foundation for the \emph{certainty-equivalent maximin property} on a regular nonparametric two-state domain. We show that a minimal efficiency
requirement, a robustness condition based on responsiveness, and a novel equity axiom—
\emph{Aversion to Attendant Gains}—jointly imply priority to the worst-off whenever the minimum certainty-equivalent welfare levels differ. The proposed equity principle is specifically tailored to uncertain
environments: rather than focusing on deterministic income differences, it captures
aversion to unequal exposure to common risks. Crucially, the result relies
only on ordinal and interpersonally noncomparable preferences, thereby avoiding
interpersonal utility comparisons and remaining fully consistent with the informational
foundations of fair social choice. Standard expected-utility preferences are included as a special case, but the result does not rely on expected utility.

A central advantage of the approach developed in this paper is that the certainty-equivalent leximin extension yields a complete
social ordering over all feasible allocations. This feature is particularly valuable for
normative analysis in environments where efficiency considerations alone provide
insufficient guidance, and where institutional, informational, or incentive constraints
limit the set of feasible outcomes. In such contexts, policymakers must often choose
among imperfect alternatives. The leximin extension considered here provides a
principled criterion for ranking feasible policies by maximizing the ordering subject
to the relevant constraints. Potential applications include the evaluation of insurance
schemes, social protection against aggregate risks, and policies aimed at mitigating
macroeconomic or catastrophic shocks. 

A natural next step is to extend the analysis beyond two states. The two-state model isolates the risk-exposure comparison at the heart of Aversion to Attendant Gains, but a richer state space introduces interactions among equity comparisons across different pairs of states and may require additional structure, such as separability or coherent pairwise-state conditions. Extending the certainty-equivalent maximin conclusion to environments with finitely many states beyond the two-state case, and identifying the additional conditions required for such an extension, is left for future research.

\newpage
\begin{singlespace}
\bibliographystyle{apalike}
\bibliography{references}

@article{adler2006inequality,
  title={Inequality and uncertainty: Theory and legal applications},
  author={Adler, Matthew D and Sanchirico, Chris William},
  journal={U. Pa. L. Rev.},
  volume={155},
  pages={279},
  year={2006},
  publisher={HeinOnline}
}

@article{diamond1967cardinal,
  title={Cardinal welfare, individualistic ethics, and interpersonal comparison of utility: Comment},
  author={Diamond, Peter A},
  journal={Journal of Political Economy},
  volume={75},
  number={5},
  pages={765--766},
  year={1967},
  publisher={The University of Chicago Press}
}

@article{epstein1992quadratic,
  title={Quadratic social welfare functions},
  author={Epstein, Larry G and Segal, Uzi},
  journal={Journal of Political Economy},
  volume={100},
  number={4},
  pages={691--712},
  year={1992},
  publisher={The University of Chicago Press}
}

@article{fleurbaey2010assessing,
  title={Assessing risky social situations},
  author={Fleurbaey, Marc},
  journal={Journal of Political Economy},
  volume={118},
  number={4},
  pages={649--680},
  year={2010},
  publisher={University of Chicago Press Chicago, IL}
}

@incollection{fleurbaey2008utilitarianism,
  title={Utilitarianism versus fairness in welfare economics},
  author={Fleurbaey, Marc and Maniquet, Fran{\c{c}}ois},
  booktitle={Justice, political liberalism, and utilitarianism: Themes from Harsanyi and Rawls},
  pages={263--280},
  year={2008},
  publisher={Cambridge University Press}
}

@book{fleurbaey2011theory,
  title={A theory of fairness and social welfare},
  author={Fleurbaey, Marc and Maniquet, Fran{\c{c}}ois},
  year={2011},
  publisher={Cambridge University Press}
}

@article{harsanyi1955cardinal,
  title={Cardinal welfare, individualistic ethics, and interpersonal comparisons of utility},
  author={Harsanyi, John C},
  journal={Journal of Political Economy},
  volume={63},
  number={4},
  pages={309--321},
  year={1955},
  publisher={The University of Chicago Press}
}

@article{maniquet2004fair,
  title={Fair production and allocation of an excludable nonrival good},
  author={Maniquet, Fran{\c{c}}ois and Sprumont, Yves},
  journal={Econometrica},
  volume={72},
  number={2},
  pages={627--640},
  year={2004},
  publisher={Wiley Online Library}
}

@article{miyagishima2019fair,
  title={Fair criteria for social decisions under uncertainty},
  author={Miyagishima, Kaname},
  journal={Journal of Mathematical Economics},
  volume={80},
  pages={77--87},
  year={2019},
  publisher={Elsevier}
}

@article{miyagishima2022efficiency,
  title={Efficiency, equity, and social rationality under uncertainty},
  author={Miyagishima, Kaname},
  journal={Economic Theory},
  volume={73},
  number={1},
  pages={237--255},
  year={2022},
  publisher={Springer}
}

@article{moulin1987egalitarian,
  title={Egalitarian-equivalent cost sharing of a public good},
  author={Moulin, Herve},
  journal={Econometrica: Journal of the Econometric Society},
  pages={963--976},
  year={1987},
  publisher={JSTOR}
}

@article{pazner1978egalitarian,
  title={Egalitarian equivalent allocations: A new concept of economic equity},
  author={Pazner, Elisha A and Schmeidler, David},
  journal={The Quarterly Journal of Economics},
  volume={92},
  number={4},
  pages={671--687},
  year={1978},
  publisher={MIT Press}
}

@book{rawls2020theory,
  title={A theory of justice: Revised edition},
  author={Rawls, John},
  year={2020},
  publisher={Harvard University Press}
}

@book{sen2018collective,
  title={Collective choice and social welfare},
  author={Sen, Amartya},
  year={2018},
  publisher={Harvard University Press}
}

@article{sen1979personal,
  title={Personal utilities and public judgements: or what's wrong with welfare economics},
  author={Sen, Amartya},
  journal={The Economic Journal},
  volume={89},
  number={355},
  pages={537--558},
  year={1979},
  publisher={Oxford University Press Oxford, UK}
}
\end{singlespace}

\end{document}